%% file: arxiv.tex
\pdfoutput=1
\documentclass[11pt,letterpaper,twocolumn]{article}
\usepackage{multirow,algorithm}
\usepackage[noend]{algorithmic}
\usepackage{cite}
\usepackage[T1]{fontenc}
\usepackage{amsmath,amssymb}
\usepackage[nohelv,nott]{newtxtext}
\usepackage{newtxmath}
\usepackage{geometry}
\usepackage{graphicx,booktabs,tabularx,array,capt-of,xurl,enumitem,ragged2e}
\usepackage{labpreprint}
\fancyhfoffset[L,R]{0pt}
\title{Verified, but Maintainable?}
\subtitle{Measuring Repair Cost in Agentic Proof Engineering}
\author{Ning Zhang\affilmark{1}, Nongyu Di\affilmark{1}, Zenan Li\affilmark{2},
  Yuan Yao\affilmark{1}, Taolue Chen\affilmark{3}, Xiaoxing Ma\affilmark{1}}
\affiliations{\affilmark{1}Nanjing University\qquad
  \affilmark{2}ETH Zurich\qquad
  \affilmark{3}Birkbeck, University of London}
\runningtitle{Verified, but Maintainable?}
\runningauthor{Zhang et al.}
\acceptedby{ICSE 2027}

\newcommand{\artifactlink}{\url{https://github.com/ningZhang-cs/ProofGAUGE-artifact}}
\input{macros}
\renewcommand{\suppref}[2]{\ref{#1}}
\renewcommand{\mainref}[2]{\ref{#1}}

\newenvironment{IEEEkeywords}{\par\vskip 2pt\begingroup
  \setlength{\leftskip}{.035\linewidth}\setlength{\rightskip}{\leftskip}%
  \fontsize{10}{12}\selectfont\color{PaperMuted}\noindent\textit{Keywords.}\enspace\ignorespaces}
  {\par\endgroup}
\newenvironment{rqanswerbox}[1]{\begin{finding}{#1}}{\end{finding}}
\newenvironment{rqanswercompactbox}[1]{\begin{finding}{#1}}{\end{finding}}
\renewcommand{\appara}[1]{\lead{#1.}}

\makeatletter
\newcommand{\ieeefloatsizes}{%
  \def\small{\fontsize{9}{10.5}\selectfont}%
  \def\footnotesize{\fontsize{8}{9.5}\selectfont}%
  \def\scriptsize{\fontsize{7}{8}\selectfont}}
\renewcommand{\@floatboxreset}{\reset@font\ieeefloatsizes\footnotesize\@setminipage}
\makeatother

\begin{document}
\twocolumn[{%
  \maketitle
  \input{sections/00-abstract}

  \vspace{.75em}%
}]

\input{sections/01-introduction}

\input{sections/03-problem-definition}

\input{sections/04-proofgauge}

\input{sections/05-study-design}

\input{sections/06-results}

\input{sections/08-discussion}

\input{sections/10-related-work}

\input{sections/11-conclusion}

\input{sections/13-data-availability}

\referencepage
\bibliographystyle{IEEEtran}
\bibliography{references}

\onecolumn
\supplementary{\tool{} Methods and Diagnostics}
\input{sections/12-supplement}

\end{document}

%% file: macros.tex
\lstdefinelanguage{Verus}{
  morekeywords={proof,fn,ensures,requires,assert,forall,exists,if,else,let,by,verus,pub},
  sensitive=true,
  morecomment=[l]{//},
  morestring=[b]"
}

\newcommand{\tool}{\textsc{ProofGAUGE}}
\newcommand{\toolintro}{\tool}
\newcommand{\verus}{Verus}
\newcommand{\coq}{Rocq}
\newcommand{\coqintro}{Rocq (formerly known as Coq)}
\newcommand{\codexcli}{Codex CLI}
\newcommand{\agycli}{Antigravity CLI}
\newcommand{\codexmodel}{GPT-6.1-Terra}
\newcommand{\geminimodel}{Gemini 4 Hydrogen}
\newcommand{\solmodel}{GPT-6.2-Sol}
\newcommand{\ple}{PLE}
\newcommand{\plefull}{proof-local edits}

\newcommand{\maincost}{\ple{} cost}
\newcommand{\maincostcap}{\ple{} cost}

\newcommand{\repaircost}[4]{\mathcal{C}_{#1}(#2,#3;#4)}
\newcommand{\costgap}[5]{\mathcal{G}_{#1}(#2,#3,#4;#5)}

\newcommand{\appara}[1]{%
  \vspace{0.25em}\noindent\textbf{#1.}\hspace{0.25em}%
}

\providecommand{\suppref}[2]{#2}
\providecommand{\mainref}[2]{#2}

\newif\ifcompactrepairprompt

\providecommand{\artifactlink}{\url{https://anonymous.4open.science/r/ProofCARE-6AEB}}

%% file: sections/00-abstract.tex
\begin{abstract}
LLM proof agents increasingly produce verifier-accepted proofs, but acceptance is only a snapshot: it shows that the current program, specification and proof are consistent,
not how much repair effort the proof will require as the verified artifact evolves.
We introduce \tool{}, a controlled proof-evolution framework that measures proof maintainability in agentic proof engineering. For each verification task, \tool{} compares verifier-accepted proof variants under the same evolution event, repairs the resulting artifacts, and validates the repairs with the verifier.
The framework records the edits made during repair, together with token usage and elapsed repair time.
Across \verus{}, a verifier for Rust programs, and \coq{}, an interactive theorem prover, verifier-accepted proofs of the same task vary substantially in repair cost.
We further show that pre-repair signals can identify 
lower-cost proofs more reliably than random choice under task-held-out evaluation. Learned proof-selection strategies reduce repair cost across both \verus{} and \coq{}, outperforming length-based selection on edit cost in \coq{} and on operational token and runtime costs in \verus{}. \tool{} thus reframes proof-agent evaluation from asking whether an agent can produce a proof that verifies today to asking how much future repair effort that proof leaves behind.
\end{abstract}


%% file: sections/01-introduction.tex
\section{Introduction}

Verified software includes specifications and machine-checked proofs that must be maintained alongside the implementation~\cite{necula1997proof,staples2014productivity,ringer2019qed}.
Developers must both construct these proofs and repair them as the program or specification evolves~\cite{ringer2018adapting,ringer2021proof,reichel2023prism}.

LLM agents are beginning to lower the construction cost.
Recent systems synthesize or repair proofs for \verus{}, \coq{} and Lean~\cite{aggarwal2024alphaverus,yang2025autoverus,chen2025safe,di2026verusyn,thompson2025rango,first2023baldur,lu2024proofautomation,yang2023leandojo}, while post-processing systems simplify accepted proofs with verifier feedback~\cite{gu2025proofoptimizer}.
Once incorporated into a repository, however, these proofs must evolve with the program, specification, and dependencies. A proof that verifies today may still be costly to repair tomorrow.

Existing evaluations primarily assess proof-construction success and resource cost~\cite{aggarwal2024alphaverus,thompson2025rango,yang2023leandojo}.
Recent work also measures whether unchanged proofs survive program refactorings, explicitly distinguishing survival from repair cost~\cite{mandiga2026refactorproof}.
Neither establishes whether accepted proofs for the same obligation (the property to be proved) will be equally easy to repair after a change. We therefore study \emph{proof maintainability in agentic proof engineering}: the repair cost left by an accepted proof under an explicit future change and repair setting.

This perspective naturally leads to two  research questions: %

\begin{description}
    \item[RQ1] {\em Do verifier-accepted proofs for the same obligation exhibit different repair costs when they face the same future change?}
    \item[RQ2] {\em If such variance exists, can information available before repair identify which accepted proof will incur lower repair cost under that change?}
\end{description}

\noindent These questions require matched comparisons. If proofs come from different theorems or encounter different changes, their repair costs may differ because one obligation or change is harder, rather than because of proof structure. The compared proofs must therefore start from the same obligation and face the same change and repair conditions.

Technically, we introduce \toolintro{}, a controlled proof-evolution framework for agentic proof engineering. \tool{} uses a paired design: %
for each seed task, it takes two distinct verifier-accepted proof variants, applies the same evolution event (e.g., a program or specification change) to both, and repairs both evolved artifacts under the same repair setting.
Each repaired artifact must pass the verifier before its repair cost is recorded. Cost differences therefore reflect the structure of accepted proofs under a controlled future, with theorem difficulty, event difficulty, verifier configuration, prompt and repair budget held fixed.

\tool{} measures both changes to proof artifacts and the resources required for repair. Its primary cost metric counts the proof edits made in a successful repair.
We record repair success separately, and use the repair agent's token usage and elapsed time to describe operational costs.

The repair observations also enable us to study whether repair cost can be predicted before repair. For each comparison, we extract features available from the accepted proofs and the specified change, including proof size, organization and their relationship to the change. We combine these features with observed repair costs to learn which variant is likely to require less repair effort. Evaluation on theorem tasks excluded from training assesses whether the learned predictors generalize to unseen tasks.

\begin{figure*}[!t]
\centering
\includegraphics[width=1.0\textwidth]{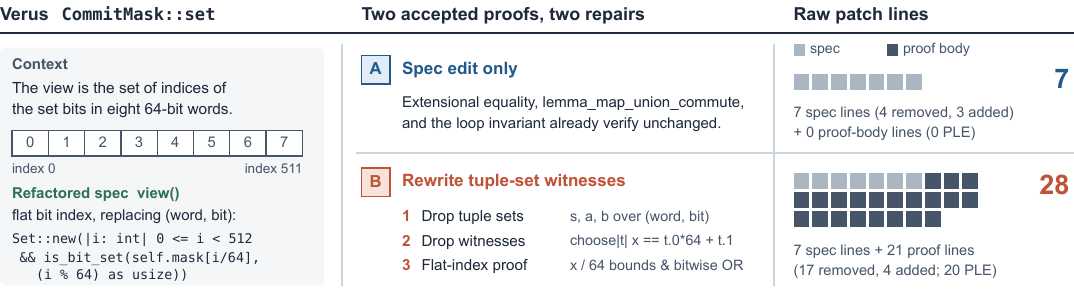}
\caption{%
Running \verus{} case (\texttt{CommitMask::set}). Both proofs share the 7-line \texttt{view} edit (4 removed, 3 added): A survives unchanged (7 raw lines; 0 \ple{} / 0 proof lines), while B's tuple-set witnesses break (28 raw lines: 7 spec + 21 proof lines; 20 \ple{}).}
\label{fig:running-case}
\end{figure*}

\smallskip
\noindent{\bf Evaluation.}
We instantiate the framework in two proof-engineering settings. \verus{} verifies Rust programs using an SMT solver, an automated engine for checking logical formulas~\cite{lattuada2024verus}. Developers state properties of the program and add intermediate assertions or lemmas to guide the solver. \coqintro{} is an interactive theorem prover; its proof scripts use tactics (i.e., commands that reduce proof goals to simpler subgoals) and construct a proof checked by the system~\cite{bertot2004coqart}. Our primary evaluation contains 485 \verus{} and 678 \coq{} proof-pair/event comparisons (1,163 total across 441 tasks and 26 real-world repositories). Within these retained comparisons, proofs that all verify before the change incur different repair costs after the same change. This result exposes the lifecycle problem directly: verifier acceptance does not make accepted proofs interchangeable once the surrounding artifact evolves.

For pre-repair prediction, we evaluate whether proof and event information can predict which accepted proof will incur lower repair cost.
Under repeated task-held-out evaluation, pre-repair features identify lower-cost proofs better than Random in both settings. In \coq{}, learned models significantly beat both Random and Greedy (fewer lexical tokens) on edit cost, whereas Greedy does not significantly beat Random. In \verus{}, learned classifiers edge Greedy on edit cost while reversing Greedy's token and runtime penalties. Useful views also differ: combining proof and event features gives the largest regret recovery in \verus{}, versus compact size and layout in \coq{}.

\smallskip
\noindent\emph{Summary.}
This paper makes the following contributions.
\begin{itemize}
  \item %
We formulate proof maintainability in agentic proof engineering as a
  lifecycle repair-cost problem under controlled evolution, beyond verifier
  acceptance or proof size.
  \item  We present \tool{}, a proof-evolution framework that compares accepted
  proof variants under shared changes and repair settings, records verifier-passing repair costs, and supports prediction from pre-repair information.
  \item We instantiate \tool{} for \verus{} and \coq{}, showing repair-cost
  variance among accepted proofs and identifying pre-repair information for
  lower-cost proof prediction.
\end{itemize}

%% file: sections/03-problem-definition.tex
\section{Background and Motivation}
\label{sec:motivation}

Verified software offers strong assurance by carrying machine-checked evidence
that an implementation satisfies its specification~\cite{necula1997proof,
ringer2019qed}.  Verified systems include kernels~\cite{klein2009sel4}, cryptographic
libraries~\cite{zinzindohoue2017haclstar}, compilers~\cite{leroy2009formal},
and storage systems~\cite{chen2015fscq}.

This assurance comes with a lifecycle cost.  A verified artifact is not only an
implementation, but also a collection of specifications, loop invariants (i.e., properties
maintained by each iteration), auxiliary lemmas (i.e., reusable proved facts), proof
scripts, annotations, and verifier-facing structure that must be
constructed and kept consistent with the code.  In large verification projects,
proof development can dominate the engineering effort, and proof artifacts
often grow beyond the size of the executable implementation they
justify~\cite{staples2014productivity,ringer2019qed}.


Agent-generated proofs enter this same maintenance lifecycle when incorporated into a repository. Changes in the program, specification, dependencies, or proof context may require these proofs to be updated.

The evaluation problem is therefore not just whether an agent finds an accepted proof, but what maintenance cost that proof leaves behind. We call this lifecycle concern, measured under an explicit repair setting, \emph{proof maintainability in agentic proof engineering}. A proof that verifies today may still be difficult to adapt tomorrow, and two accepted proofs for the same obligation may leave very different costs when the surrounding artifact evolves.

\appara{Running example}
Figure~\ref{fig:running-case} presents a \verus{} memory-allocator task (\texttt{CommitMask::set}) modeling an eight-word bitmap (512 commit bits). Its specification \texttt{view} maps set bits to logical commit indices, and \texttt{set} computes the bitwise OR across all eight words to establish view union. Originally, \texttt{view} constructs an intermediate set of \texttt{(word, bit)} pairs mapped to \texttt{word * 64 + bit}. The maintenance event refactors \texttt{view} to represent the set directly by flat bit indices \texttt{0 <= index < 512} via \texttt{index / 64} and \texttt{index \% 64}, preserving the external contract of \texttt{set}. This illustrates representation refactoring; our study also covers contract evolution, execution-behavior changes, and boundary-case support.

Two accepted proofs of \texttt{set} establish the original union contract. After \texttt{view} is refactored to flat indices, Variant~A---combining extensional set equality, \texttt{lemma\_map\_union\_commute}, and the loop invariant---already verifies unchanged (0 \ple{} / 0 proof lines; 7 raw lines total from the \texttt{view} edit). Variant~B instead unpacks three intermediate \texttt{(word, bit)} tuple sets and builds \texttt{choose} witnesses (\texttt{x == t.0 * 64 + t.1}) across two \texttt{assert forall} blocks. Tied to the old tuple-set representation, Variant~B breaks; the repair agent deletes 17 proof lines (16 nontrivial plus a brace) and adds 4 quotient/remainder lines, incurring 20 \ple{} (21 raw proof lines; 28 total) under the same repair setting.

Proof maintainability is therefore not determined by verifier acceptance alone. We characterize it through the repair burden left by an accepted proof as its task evolves under a specified repair setting. Proof size, tactic counts and other static features may help anticipate that burden, but do not replace its measurement through verified repair. This motivates a controlled evaluation that compares accepted proofs under the same change and repair conditions.

%% file: sections/04-proofgauge.tex
\section{Repair-Cost Gaps Between Accepted Proofs}
\label{sec:proofgauge}

Recall the first research question (RQ1): \emph{can verifier-accepted proofs for the same obligation differ in proof maintainability in agentic proof engineering}?

As a lifecycle property,
maintainability is difficult to measure directly because it is only exposed when the verified artifact evolves and the proof must be repaired.
To make it observable, we build \tool{}, a framework that places verifier-accepted proof variants under controlled artifact evolution.
We then use \tool{} to compare proof variants for the same task under the same evolution event, using verifier-passing repair cost as the observable outcome in an agentic repair workflow.

\begin{figure*}[!t]
\centering
\includegraphics[width=1.0\textwidth]{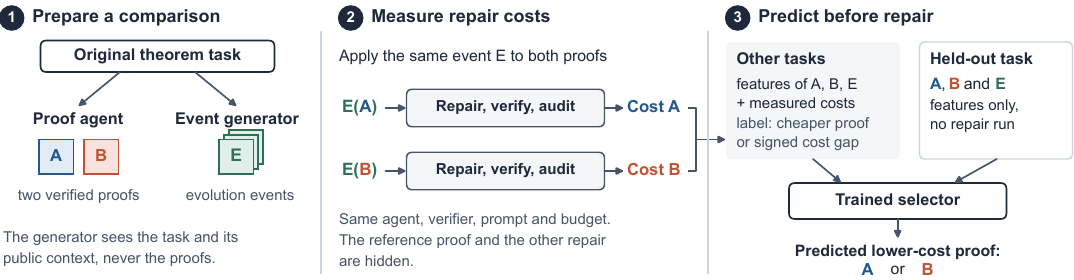}
\caption{\tool{} compares two verifier-accepted proofs for the same task under the same event and repair setting. Verifier-passing, audited repairs yield paired cost observations. Selection uses only pre-repair proof structure, public event context, and their interaction; costs measured on other tasks supervise the task-held-out predictor.}
\label{fig:method-overview}
\end{figure*}

\subsection{Controlled Paired Comparisons} \label{sec:proofgauge_app}
\tool{} measures proof maintainability in agentic proof engineering through paired comparisons.
Figure~\ref{fig:method-overview} illustrates the overall pipeline of \tool{}.
Algorithm~\ref{alg:paired-measurement} details how candidate proofs and evolution events are combined to produce repair-cost measurements and pre-repair prediction records.
Specifically, each comparison starts from a theorem-level seed task and generates candidate proofs.
The proving agent completes the proof while preserving the theorem statement or program specification and executable behavior. Separate runs use the same stage-specific prompt in independent workspaces. We do not explicitly set or vary the model temperature across these runs.
\tool{} keeps only candidates that pass the verifier without proof-bypassing constructs (e.g., \texttt{assume}, \texttt{admit}, or \texttt{Axiom}).
Within each task's pairing pool, verifier-accepted candidates that differ only in comments or whitespace are deduplicated, and one distinct pair $(A,B)$ is selected for comparison by choosing the two most structurally distinct candidates.
\tool{} then creates a feasible evolution event, meaning that the evolved artifact has a verifier-passing reference solution.
It applies the same evolution event to both variants, repairs the evolved artifacts under the same repair setting, and records the resulting repair costs after verifier checking.

The paired design makes the repair-cost gap interpretable as a proof-level maintainability difference through three controls.
\begin{itemize}
  \item {Valid task.}  A seed task is selected only if it is provable, i.e., a proof is successfully produced and passes the verifier.

  \item {Same setting.}  The two proof variants face the same evolution event, verifier, repair agent, prompt and budget, so the comparison does not mix proof choice with task or event difficulty.

  \item {Context boundary.}  The event is generated without seeing the compared proofs. Each repair run receives the public event description and task changes, but neither the event's reference solution nor the other variant's repair.
\end{itemize}

The repair instructions require implementing the event while preserving specifications and behavior outside it. Before measuring a successful repair, we also check for disallowed proof escapes and consistency with the public change, including the changed theorem statement in \coq{} and non-proof event edits in \verus{}.

Each paired comparison records the repair outcome, repair costs, and the pre-repair information used later for prediction: accepted proofs, event context, and proof--event interactions visible before repair. (The supplementary material gives the full prompts and detailed settings.)

\begin{algorithm}[t]
\caption{Paired repair-cost measurement}
\label{alg:paired-measurement}
\footnotesize
\begin{algorithmic}[1]
\REQUIRE Tasks $T$; proving agent $G$; event generator $H$; verifier $V$; repair setting $R$
\ENSURE Records $D$ with features $x$, outcomes $o$, and costs $c$
\STATE $D \gets \varnothing$
\FOR{each task $t \in T$}
  \STATE $P \gets \mathrm{VerifyAudit}(\mathrm{GenerateCandidates}(G,t),V)$
  \STATE $Q \gets \mathrm{ConstructDistinctPairs}(P)$
  \STATE $\mathcal{E} \gets \mathrm{ValidateEvents}(\mathrm{GenerateEvents}(H,t),P,V)$
  \FOR{each $((A,B),e) \in Q \times \mathcal{E}$}
    \STATE $u \gets \mathrm{PublicContext}(e)$
    \STATE $x \gets \mathrm{PreRepairFeatures}(A,B,u)$
    \STATE $(A',B') \gets \mathrm{IndependentRepair}(A,B,u,R)$
    \STATE $(o,c) \gets \mathrm{AuditMeasure}(A',B';A,B,e,V)$
    \STATE $D \gets D \cup \{(t,A,B,e,x,o,c)\}$
  \ENDFOR
\ENDFOR
\RETURN $D$
\end{algorithmic}
\end{algorithm}

\begin{figure*}[!t]
    \centering
    \includegraphics[width=\textwidth]{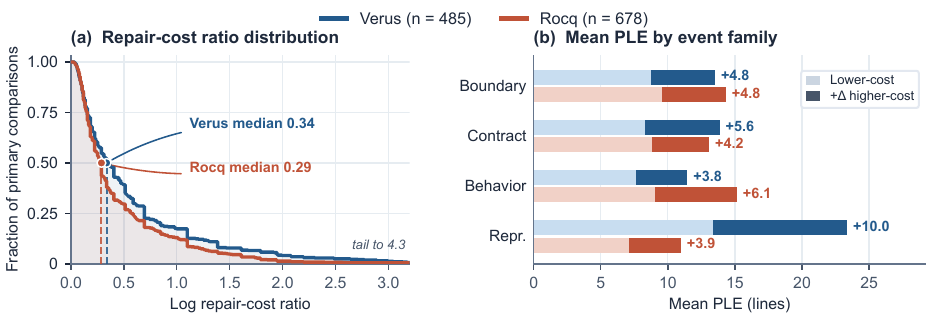}
\caption{Repair-cost gaps among verifier-accepted proof variants.
Panel~(a) shows, for each threshold, the share of directional comparisons whose log repair-cost ratio is at least that threshold, where the ratio is \(\log((1+\mathrm{higher})/(1+\mathrm{lower}))\).
Dashed markers indicate the median log-ratio for each ecosystem.
Panel~(b) shows each event family's average lower-cost and higher-cost \maincost{}: the pale segment is the lower-cost average, the solid extension is the added higher-cost burden, and labels give the average \ple{} gap.}
    \label{fig:cost-variance}
\end{figure*}
\subsection{Evolution Events and Repair Costs}

\subsubsection{Evolution Events}
An evolution event is a future change that exposes proof maintainability through repair.
We model events as artifact-level changes rather than arbitrary text mutations.
The event generator receives the original task and public context without the compared proof variants. Its prompt requests an evolved task, a public patch, an event description and a complete reference proof that must pass the verifier. The prompt specifies the four event categories and asks for a concrete maintenance intent, expected behavior, and rationale for why the change is plausible for the original task. Thus, each event connects a maintenance request to an explicit task modification. Events cover four common ways verified artifacts evolve.

\begin{itemize}
  \item {Contract evolution} modifies public specifications, for example by strengthening postconditions, weakening preconditions (requirements on callers), or adding guarantees about unchanged state, length, or preservation.

  \item {Execution-behavior evolution} changes executable behavior, requiring the proof to follow the new implementation.

  \item {Boundary-case support} expands the artifact to handle a previously unsupported input or edge case, such as empty input, zero, singleton input, or maximum/minimum bounds.

  \item {Representation refactoring} restructures helper predicates, ghost state (i.e., verification-only state erased from executable code), auxiliary lemmas, or abstraction boundaries while preserving the intended external behavior.
\end{itemize}

The public context records the event family, affected declarations, changed symbols, patch-size summaries and repair intent. We exclude changes confined to proof editing and require the reference proof to verify the evolved task, establishing that the new requirements are feasible. The reference proof is hidden from repair runs. Both ecosystems cover the four event categories above.

\subsubsection{Repair-Cost Definitions}\label{sec:repair-cost-definition}
For a repair that passes the verifier, we denote its cost by \(\repaircost{m}{\pi}{\Delta}{R}\), where \(\pi\) is the accepted proof variant, \(\Delta\) is the evolution event, \(R\) is the repair setting, and \(m\) is the cost definition.
Our primary artifact-level cost is \plefull{} (\ple{}, \(m=\mathrm{edit}\)): added plus deleted lines within the proof scope between the post-event evolved artifact and the verified repaired artifact. A replacement counts as both a deletion and an addition. In both ecosystems, the extractor isolates proof-local edits after the public change has been merged: the \verus{} extractor classifies edits to explicit proof steps and local proof context using a comment- and string-aware scope parser, while the \coq{} extractor counts edits within the target theorem's proof body.
If the evolved artifact already verifies, \(\repaircost{\mathrm{edit}}{\pi}{\Delta}{R}=0\); if repair fails verification, no finite \ple{} value is assigned.
We also consider two (auxiliary) operational costs: repair-agent token usage (\(m=\mathrm{tok}\)), and elapsed repair time (\(m=\mathrm{sec}\)).

Given two accepted proof variants $\pi_A$ and $\pi_B$ for the same task under the same event and repair setting, we define the signed log cost gap
\begin{equation}
\label{eq:signed-log-cost-gap}
\costgap{m}{\pi_A}{\pi_B}{\Delta}{R}
=
\log
\frac{1+\repaircost{m}{\pi_B}{\Delta}{R}}{1+\repaircost{m}{\pi_A}{\Delta}{R}}.
\end{equation}
Positive values indicate that \(\pi_A\) is cheaper to repair than \(\pi_B\), negative values indicate that \(\pi_B\) is cheaper, and zero indicates a tie.
We use the log transform because it preserves ordering, handles zero-cost repairs through the \(+1\) offset, and reduces the influence of extreme cost ratios.
For descriptive plots, we also report the absolute cost gap in the original cost unit.

\subsection{Experiments and Results}
\subsubsection{Datasets and Execution Environment}\label{sec:primary-dataset}

We instantiate the paired design symmetrically across two ecosystems: \verus{} samples evenly across all 9 projects in the 849-task VeruSAGE-Bench~\cite{yang2025verusage}, and \coq{} samples evenly across all 17 compilable CoqStoq repositories (851 tasks)~\cite{thompson2025rango}.
From these pools, \tool{} generates distinct verified proof pairs and four balanced events per task (one per category), yielding 227 complete \verus{} tasks (908 events, 1,816 repair trials) and 240 complete \coq{} tasks (960 events, 1,920 trials).

The primary RQ1 sets retain all strict non-tie comparisons with audited, verifier-passing repairs on both sides: 485 \verus{} comparisons (207 tasks, 9 projects) and 678 \coq{} comparisons (234 tasks, 17 projects), totaling 1,163 comparisons across 441 tasks.

Both ecosystems share a unified execution setup: \codexcli{} 0.174.0 with \codexmodel{}, high reasoning effort, clean workspaces with predefined prompts, verifier timeouts of 90\,s (\verus{}) and 60\,s (\coq{}), and a strict 300\,s per-attempt repair budget (retrying only transient network/rate-limit errors); all 1,163 primary comparisons finish within 300\,s.

\subsubsection{Repair-Cost Gaps}
Primary paired comparisons show substantial repair-cost gaps between accepted proofs of the same obligation. In \verus{}, lower-cost proofs split evenly across pair positions (257 first, 228 second) and average 9.7 vs.\ 15.8 \ple{} lines (mean gap 6.2; median log-ratio 0.34). In \coq{}, the split is 322 vs.\ 356, averaging 8.7 vs.\ 13.5 \ple{} lines (mean gap 4.8; median log-ratio 0.29; Figure~\ref{fig:cost-variance}).

The gap spans all event families.
\verus{} exhibits a heavier relative-ratio tail with representation refactoring yielding the largest mean gap, whereas \coq{} gaps are more uniform across families.
Every family separates lower- and higher-cost variants, confirming that verifier acceptance alone does not predict repair cost.

\subsection{Repair-Cost Validation}
\label{sec:measure-validity}

The main RQ1 analysis uses patch-auditable PLE costs and successful outcomes on both sides. A one-sided repair failure means that both original proofs were accepted, but only one is successfully repaired after the change. We examine alternative repair-cost definitions that include such failures, and repeated repairs that assess run-to-run stability.

\begin{figure}[!t]
\centering
\includegraphics[width=0.96\columnwidth]{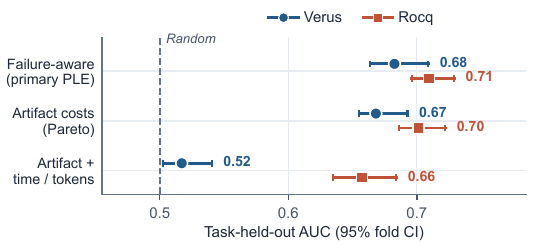}
\caption{Repair-cost validation.
Markers report measure-sensitivity diagnostics under alternative lower-cost labels.
Error bars show 95\% confidence intervals, and the dashed line marks chance AUC.
Prediction remains above chance under these alternative labels; exact row and task counts are reported in Supplementary Table~\suppref{tab:label-sensitivity}{III}.}
\label{fig:repair-cost-sensitivity}
\end{figure}

\subsubsection{Repair-Cost Sensitivity}
The failure-aware rule prefers a successful or surviving repair over a failed or costlier one. Using strictly pre-repair structural features (excluding verifier runtime and solver counts, using the lower-cost prediction task of RQ2), we also test composite rules: artifact costs (pre-repair survival, \ple{}, and raw edits) prefer one repair if it is no worse on every measure and strictly better on at least one; the runtime-augmented rule additionally requires elapsed repair time to be no worse (otherwise unassigned). Figure~\ref{fig:repair-cost-sensitivity} shows strong above-chance discrimination under failure-aware and artifact-cost rules (AUC 0.68 and 0.67 in \verus{}; 0.71 and 0.70 in \coq{}), whereas adding elapsed time drops AUC to 0.52 in \verus{} and 0.66 in \coq{}, confirming runtime and tokens as auxiliary costs.

\subsubsection{Repeated-Repair Stability}

\begin{figure}[!t]
\centering
\includegraphics[width=\columnwidth]{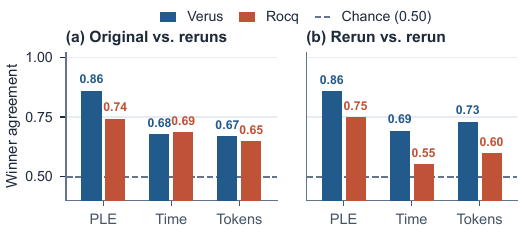}
\caption{Repeated-repair stability.
We rerun repair four additional times on 32 large-gap pair/events per ecosystem.
Panel~(a) reports how often reruns agree with the original lower-cost side; Panel~(b) reports pairwise agreement among the four independent reruns (dashed line: 0.50 chance).
\maincostcap{} achieves the highest directional stability in both ecosystems.}
\label{fig:repair-repeatability}
\end{figure}

We next select 32 large-gap pair/events per ecosystem and rerun repair four additional times for each side.
Figure~\ref{fig:repair-repeatability} summarizes the repeated-repair results.
\maincostcap{} shows higher winner stability than elapsed time and token usage in both ecosystems: against the original run (0.861 vs.\ 0.677/0.669 in \verus{}; 0.744 vs.\ 0.688/0.648 in \coq{}) and across independent rerun pairs (0.859 vs.\ 0.693/0.730 in \verus{}; 0.750 vs.\ 0.552/0.599 in \coq{}, where operational costs drop near chance).
These reruns do not make \maincost{} model-independent ground truth, but show greater directional stability for it than for elapsed time and token usage under our repair setting.

\begin{rqanswerbox}{Answer to RQ1}
Verifier-accepted proofs for the same obligation can leave substantially different future repair costs under the same evolution event and repair setting.
\maincostcap{} shows greater directional stability than elapsed time and token usage in the repeated-repair check.
\end{rqanswerbox}

%% file: sections/05-study-design.tex
\section{Predicting Maintainability Before Repair}
\label{sec:study-design}

Having shown that verifier-accepted proof variants can leave different repair costs under the same evolution event, the second research question (RQ2) asks \emph{whether proof maintainability can be predicted before repair begins}.
Because \tool{} observes maintainability through repair cost, the prediction target depends on the %
repair-cost definition.
We therefore formulate this problem as a pairwise lower-cost proof selection task: given two accepted proofs and the public event context, determine which proof will have lower repair cost under the shared evolution event and repair setting.
We evaluate this problem under the primary \maincost{} definition and auxiliary operational costs.

\subsection{Pre-Repair Maintainability Prediction}
\label{sec:study-design-app}

Each instance is a paired comparison $(\pi_A,\pi_B,\Delta,R)$: two accepted proofs for the same obligation, exposed to the same evolution event and repair setting.
For a fixed repair-cost definition \(m\), the lower-cost side is determined by the sign of the signed log cost gap \(\costgap{m}{\pi_A}{\pi_B}{\Delta}{R}\).
Classifiers predict the lower-cost side directly; regressors predict the signed log gap and use its sign to choose a side.

The prediction model receives only information available before repair: the two accepted proof variants, the public event context, and proof-event interactions.
It cannot use repaired proofs, repair traces, repair time, token usage, verifier cost, file paths, task identifiers, or event identifiers.

\subsection{Features and Models}
\label{sec:study-design-features}

For each pair, we build features from differences between the two proofs, such as proof-line counts, intermediate-step counts, lemma references, and textual overlap between proofs and changes.
Because the A/B order is arbitrary, using differences makes the representation change sign when the pair is reversed.
We also include public event context (event family), together with proof--event linkage features such as affected-symbol hits and event-token matches.
The interaction features allow the model to condition proof differences on the available event description.

For this study, we group the pre-repair features in Table~\ref{tab:features} by the information they capture. Size and layout features summarize text size and organization through line and token counts, proof density, comments, and proof-block statistics. Explicit reasoning denotes visible intermediate reasoning: assertions state intermediate facts, case splits separate alternatives, and helper-lemma calls reuse proved facts. Automation cues capture textual indicators of reasoning delegated to automation. Dependency context records referenced lemmas and surrounding declarations. Event linkage counts matches between proof text and the event's changed symbols or tokens. The concrete features differ across \verus{} and \coq{} while serving these common roles.

The \emph{Proof scaffold} view combines explicit reasoning, automation, and dependency features from Table~\ref{tab:features}: quantifiers express properties over values, triggers guide instantiation, and extensional equality checks elementwise equality. Code names denote assertions (\texttt{assert}), witnesses (\texttt{choose}), unfolding (\texttt{reveal}), case analysis, rewriting, and lemma application. Proof bullets mark subgoals, tactical chains combine tactics, and \texttt{decreases} specifies termination measures.

The final feature set contains 48 nonconstant proof-derived features for \verus{} and 52 for \coq{}.
Additionally, we compare a series of models, including logistic regression, ridge regression, random forests, ExtraTrees, and histogram gradient boosting, under each repair-cost definition.

\begin{table}[t]
\centering
\caption{Pre-repair feature groups. Features are extracted before repair from proof variants, event context %
and proof-event linkage.}
\label{tab:features}
\scriptsize
\renewcommand{\arraystretch}{1.08}
\setlength{\tabcolsep}{2pt}
\begin{tabularx}{\columnwidth}{@{}>{\raggedright\arraybackslash}p{0.23\columnwidth}>{\raggedright\arraybackslash}X>{\raggedright\arraybackslash}X@{}}
\toprule[0.8pt]
\textbf{Feature family} & \textbf{\verus{} features} & \textbf{\coq{} features} \\
\midrule[0.45pt]
Size and layout & proof lines, proof tokens, unique proof tokens, comments, executable lines, proof/\texttt{by} blocks,
block span & proof lines, proof density, proof tokens, unique proof tokens, comments \\
Explicit reasoning & \texttt{assert}, \texttt{reveal}, \texttt{choose},
invariants, lemma/proof calls, case splits, ghost/\texttt{let} bindings &
\texttt{assert}, \texttt{rewrite}, \texttt{destruct}, induction,
\texttt{apply}, \texttt{pose proof}, \texttt{split}, constructors \\
Automation cues & triggers, quantifiers, sequence operations,
extensional equality, arithmetic cues, and opaque automation & \texttt{auto},
\texttt{eauto}, \texttt{lia}, \texttt{try}, \texttt{repeat}, \texttt{solve},
tactical chains \\
Dependency context & proof functions, \texttt{requires}/\texttt{ensures} specs, and \texttt{decreases} termination annotations & lemma references, named apply/rewrite references,
proof bullets, tactic control flow \\
Event linkage & affected-symbol hits, explicit/relevant repair cues,
change-token hits, co-occurrence of old/new numeric constants & changed-symbol hits,
event-token hits in proof lines, tactic lines, and named references \\
Public event & event family &
event family \\
\bottomrule[0.8pt]
\end{tabularx}
\end{table}

\subsection{Model Comparison and Results}
\label{sec:study-design-results}

We evaluate lower-cost proof selection with task-held-out splits.
All pair/event rows from the same theorem are assigned exclusively to either the training or test set. %
We repeat 5-fold cross-validation 10 times.
For each held-out row, the trained model
predicts the lower-cost proof under the chosen repair-cost definition.
Training uses reversed-pair augmentation: each training pair is also included with A and B exchanged, the proof differences negated, and the target reversed. This prevents the arbitrary A/B order from becoming a shortcut.

For the main model comparison, classifiers use mean-normalized training weights \(w_i \propto \sqrt{|\mathcal{C}_{A,i}-\mathcal{C}_{B,i}|}\) (unit mean per fold) on both original and reversed copies. Regressors train unweighted because their signed log-gap target already encodes gap magnitude. Reported selected costs remain unweighted averages over held-out comparisons.

Within \tool{}, we evaluate \emph{Greedy}, a length-based strategy that selects the variant with fewer lexical proof tokens, alongside the learned selection strategies. \emph{Random}, which chooses a side uniformly, provides a reference for measuring their cost reductions. %

We evaluate each selection strategy by the repair cost of the proof it selects.
For a pair with realized costs \(\mathcal{C}_A=\repaircost{m}{\pi_A}{\Delta}{R}\) and \(\mathcal{C}_B=\repaircost{m}{\pi_B}{\Delta}{R}\),
selecting side \(\widehat{s}\in\{A,B\}\) receives cost \(\mathcal{C}_{\widehat{s}}\).
This selected cost is compared with two references: a random chooser with expected cost \((\mathcal{C}_A+\mathcal{C}_B)/2\), and an oracle chooser with cost \(\min(\mathcal{C}_A,\mathcal{C}_B)\).
The reported \emph{Cost} is the average selected cost;
Random-choice regret is the excess cost of Random over the oracle. \emph{Regret recovery} is $(C_{\mathrm{Random}}-C_{\mathrm{method}})/(C_{\mathrm{Random}}-C_{\mathrm{oracle}})$ for dataset-mean costs: 0 matches Random, 1 matches the oracle, and a negative value is worse than Random.
Because the goal is to reduce realized repair cost,  Cost and regret recovery are the primary metrics.
We also report AUC as a directional ranking metric. %
For AUC, classifiers are scored by the predicted probability or margin for side \(A\) being lower-cost, regressors by the predicted signed cost gap, and Greedy by the negative lexical-token difference between \(A\) and \(B\).

\begin{table}[t]
\centering
\caption{Task-held-out lower-cost proof selection: selected Cost.
Cost is the average repair cost of the proof chosen by each method; lower is better.
Token costs are in thousands.
Bold marks the lowest Cost within each ecosystem and cost definition.}
\label{tab:model-cost}
\footnotesize
\begin{tabular}{l|rrr}
\toprule[0.8pt]
\textbf{Method} & \textbf{PLE} & \textbf{Tokens} & \textbf{Seconds} \\
\midrule[0.75pt]
\multicolumn{4}{l}{\textbf{Arm: \verus{}}} \\
\midrule[0.75pt]
Random & 12.74 & 106.13K & 31.6 \\
Greedy & 11.48 & 109.98K & 32.0 \\
Logistic & 11.87 & 104.40K & 31.1 \\
Random forest classifier & \textbf{11.46} & 104.52K & 31.4 \\
ExtraTrees classifier & 11.57 & \textbf{103.12K} & 31.3 \\
Histogram gradient boosting classifier & 11.71 & 104.69K & \textbf{31.0} \\
Ridge regression & 11.96 & 106.51K & 31.3 \\
Random forest regression & 11.63 & 106.76K & 31.3 \\
ExtraTrees regression & 11.97 & 105.04K & 31.5 \\
Histogram gradient boosting regression & 12.01 & 107.25K & 31.4 \\
\midrule[0.75pt]
\multicolumn{4}{l}{\textbf{Arm: \coq{}}} \\
\midrule[0.75pt]
Random & 11.07 & 108.31K & 35.9 \\
Greedy & 10.68 & 107.91K & 35.8 \\
Logistic & 10.85 & 108.40K & 36.1 \\
Random forest classifier & 10.40 & 107.39K & 35.8 \\
ExtraTrees classifier & 10.48 & \textbf{107.20K} & \textbf{35.7} \\
Histogram gradient boosting classifier & 10.43 & 107.99K & 35.9 \\
Ridge regression & 10.87 & 107.94K & \textbf{35.7} \\
Random forest regression & \textbf{10.38} & 107.87K & 35.8 \\
ExtraTrees regression & 10.49 & 108.11K & 35.8 \\
Histogram gradient boosting regression & 10.41 & 107.60K & \textbf{35.7} \\
\bottomrule[0.8pt]
\end{tabular}
\end{table}

\begin{figure*}[t]
\centering
\includegraphics[width=1.0\textwidth]{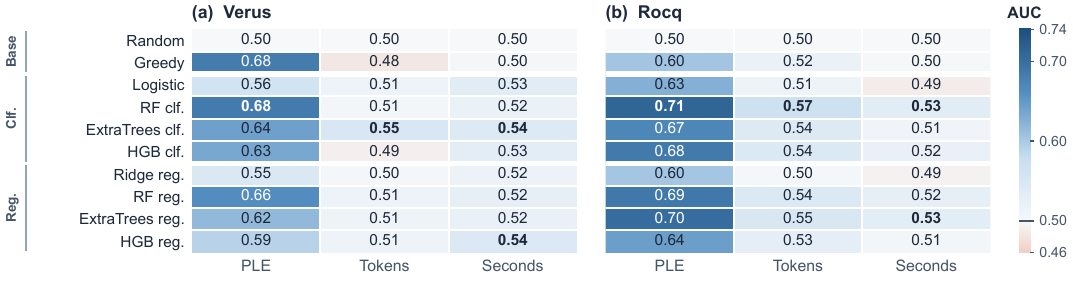}
\caption{Task-held-out lower-cost proof selection: AUC.
Each cell reports the AUC for ranking the lower-cost side under a repair-cost definition; higher is better and 0.50 corresponds to random ranking.
RF, HGB, clf., and reg. denote random forest, histogram gradient boosting, classifier, and regression, respectively.}
\label{fig:model-auc}
\end{figure*}

Table~\ref{tab:model-cost} and Figure~\ref{fig:model-auc} compare Greedy and the learned selection strategies with Random under three repair-cost definitions: \maincost{}, token usage, and elapsed time.
Table~\ref{tab:model-cost} reports the average repair cost incurred by the proof chosen by the method, and Figure~\ref{fig:model-auc} reports AUC, which measures how well the method ranks the lower-cost side.
Under the primary \maincost{} definition, learned proof-selection strategies outperform Random in both ecosystems.
In \verus{}, Random forest classifier achieves the lowest average selected \ple{} cost at 11.46 (AUC 0.683), reducing cost from 12.74 under Random and slightly edging Greedy (11.48, AUC 0.682).
In \coq{}, Random forest regression achieves the lowest selected \ple{} cost at 10.38, while Random forest classifier achieves 10.40 with the highest ranking AUC (0.710); both substantially outperform Random (11.07) and Greedy (10.68, AUC 0.604).
Table~\ref{tab:selection-uncertainty} reports theorem-task clustered bootstrap confidence intervals and paired tests against Random for the primary \maincost{} rows; Supplementary Table~\suppref{tab:table2-uncertainty}{II} reports the corresponding fold-level variance estimates.

\begin{table}
\caption{Task-cluster uncertainty for primary \maincost{} selection.
Cost and AUC intervals are theorem-task clustered bootstrap 95\% CIs;
\(p_{\mathrm{cost}}\) is a clustered paired test against Random.}
\label{tab:selection-uncertainty}
\scriptsize
\renewcommand{\arraystretch}{1.06}
\setlength{\tabcolsep}{2.5pt}
\begin{tabular*}{\columnwidth}{@{\extracolsep{\fill}}llccc@{}}
\toprule[0.8pt]
\textbf{Arm} & \textbf{Method} & \textbf{Cost [95\% CI]} & \textbf{AUC [95\% CI]} & \textbf{\(p_{\mathrm{cost}}\)} \\
\midrule[0.45pt]
\verus{} & Random & 12.74 [9.48,18.54] & 0.50 [0.50,0.50] & -- \\
\verus{} & Greedy & 11.48 [8.89,15.97] & 0.68 [0.63,0.74] & $<$0.001 \\
\verus{} & RF clf. & 11.46 [8.90,15.82] & 0.68 [0.63,0.74] & $<$0.001 \\
\midrule[0.55pt]
\coq{} & Random & 11.07 [10.08,12.20] & 0.50 [0.50,0.50] & -- \\
\coq{} & Greedy & 10.68 [9.67,11.72] & 0.60 [0.55,0.66] & 0.298 \\
\coq{} & RF clf. & 10.40 [9.47,11.41] & 0.71 [0.66,0.76] & 0.007 \\
\bottomrule[0.8pt]
\end{tabular*}
\end{table}

Random forest classifier significantly lowers mean \ple{} cost versus Random in both \verus{} ($p<0.001$) and \coq{} ($p=0.007$; Table~\ref{tab:selection-uncertainty}).
In direct theorem-clustered tests against Greedy, it significantly reduces \coq{} \ple{} cost from 10.68 to 10.40 ($p<0.001$, exact $p=0.0005$; ExtraTrees $p=0.017$), while Greedy itself does not significantly beat Random ($p=0.298$). In \verus{}, Random forest classifier slightly edges Greedy on \ple{} cost (11.46 vs.\ 11.48; $p=0.802$) without Greedy's operational penalty.
Table~\ref{tab:feature-view-results} reports regret recovery per feature family.

Auxiliary operational costs show why length heuristics fall short.
In \verus{}, Greedy incurs \emph{higher} operational cost than Random on tokens (109.98K vs.\ 106.13K; $-18.4\%$ recovery, AUC 0.484) and time (32.0\,s vs.\ 31.6\,s; $-8.3\%$ recovery), as sparser proofs can prolong SMT search. Learned classifiers instead reduce operational cost in both ecosystems: ExtraTrees attains the lowest token usage in \verus{} (103.12K, $+14.3\%$) and \coq{} (107.20K, $+6.3\%$), while HGB (31.0\,s) and HGB/ExtraTrees (35.7\,s) attain the lowest repair times.
Overall, \maincost{} provides the clearest target; tokens remain consistently predictable for learned classifiers, while elapsed time is noisier and mainly diagnostic.

\subsection{Feature and Event Diagnostics}

The main RQ2 result shows that lower-cost prediction depends on the model family and repair-cost definition.
We next explore which pre-repair information explains the lower-cost choice, and whether the answer changes across event families.

\subsubsection{Feature-View Diagnostics}

\begin{figure*}[t]
\centering
\includegraphics[width=1.0\textwidth]{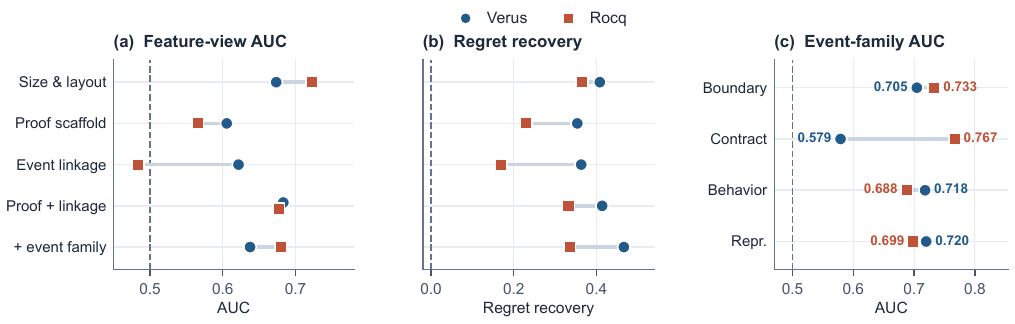}

\caption{Pre-repair prediction diagnostics under \maincost{} (10$\times$5 CV): (a--b) feature-view AUC and regret recovery; (c) event-family AUC for Table~\ref{tab:feature-view-results} reference models (\verus{}: proof+linkage RF; \coq{}: size/layout Logistic).}

\label{fig:prediction-diagnostics}
\end{figure*}

We fix the repair-cost definition to \maincost{} and compare feature views under the same task-held-out splits and model suite as Table~\ref{tab:model-cost}. For each view and ecosystem, Table~\ref{tab:feature-view-results} reports the learned model with the highest mean regret recovery and that model's corresponding AUC; Figure~\ref{fig:prediction-diagnostics}a--b shows the same results.

In \verus{}, interacting all proof and linkage features with event family achieves the highest regret recovery (0.466), while the base proof + linkage union (48 features) gives the highest AUC (0.683); event linkage alone recovers 0.363 (AUC 0.622) and proof scaffold 0.354 (AUC 0.605). In \coq{}, compact size and layout achieve both the highest recovery (0.365) and AUC (0.722), while event linkage stays near chance (AUC 0.484), reflecting the two proof surfaces: solver-facing structure and event linkage complement size in \verus{}, whereas tactic-script layout dominates in \coq{}.

\begin{table}[t]
\centering
\caption{Feature-view comparison under the \maincost{} definition.
Recovery is the fraction of random-choice regret recovered; higher AUC and Recovery are better.}
\label{tab:feature-view-results}
\begin{tabular}{l|rrrr}
\toprule[0.8pt]
\multirow{2.5}{*}{\textbf{Feature view}} &
\multicolumn{2}{c}{\textbf{\verus{}}} &
\multicolumn{2}{c}{\textbf{\coq{}}} \\
\cmidrule[0.4pt](lr){2-3}\cmidrule[0.4pt](l){4-5}
& \textbf{AUC} & \textbf{Recovery} & \textbf{AUC} & \textbf{Recovery} \\
\midrule[0.45pt]
Size and layout & 0.673 & 0.408 & \textbf{0.722} & \textbf{0.365} \\
Proof scaffold & 0.605 & 0.354 & 0.566 & 0.230 \\
Event linkage & 0.622 & 0.363 & 0.484 & 0.170 \\
All proof + linkage & \textbf{0.683} & 0.414 & 0.677 & 0.332 \\
+ event-family interactions & 0.637 & \textbf{0.466} & 0.680 & 0.335 \\
\bottomrule[0.8pt]
\end{tabular}
\end{table}

These results should not be read as a universal ranking.
Proof structure carries useful pre-repair information, but the useful form of that information depends on the proof surface.

\subsubsection{Event-Stratified Results}
\label{sec:event-conditioned-results}

Prediction difficulty also varies by event family under the same 10$\times$5 reference models (Figure~\ref{fig:prediction-diagnostics}c): refactoring (0.720), execution-behavior (0.718), and boundary cases (0.705) exceed 0.70 in \verus{} while contract evolution is hardest (0.579); in \coq{}, contract evolution leads (0.767), followed by boundary cases (0.733) and refactoring (0.699), with execution-behavior hardest (0.688).

Together, these results show that useful pre-repair information is ecosystem- and event-dependent.
Size and layout are useful, but they do not provide a language-independent definition of repair cost.

\begin{rqanswercompactbox}{Answer to RQ2}
Learned selection reliably identifies lower-cost proofs better than Random in both ecosystems under \maincost{} and operational costs, outperforming Greedy on \maincost{} in \coq{} ($p<0.001$) and reversing Greedy's token and runtime penalties in \verus{}.
The signal is ecosystem- and event-dependent: \verus{} benefits from combining proof structure, size, and event linkage, while \coq{} emphasizes compact proof size and layout.
\end{rqanswercompactbox}

%% file: sections/06-results.tex
\section{Robustness and Sensitivity Analysis}
\label{sec:validity-checks}

The main repair-cost and pre-repair prediction results above come from the controlled paired benchmark.
We organize the checks around three concerns: agent self-estimation, real-commit transfer, and repair-agent sensitivity.

\subsection{Agent Self-Estimation}
\label{sec:agent-self-estimation}

We test whether the repair agent itself can estimate repair cost without actually running repair.
For each pair/event, the agent sees the public event context and the two accepted proof variants.
We evaluate three one-shot prediction tasks: choosing the lower-cost side, estimating repair time in minutes for both sides, and estimating \ple{} lines for both sides.
The estimate-based methods choose the side with the smaller estimate.
If the agent abstains, we score the row by random fallback.

\begin{table}[t]
\centering
\caption{One-shot agent estimates across all 1,163 primary pairs (\codexmodel{}, high effort).
Learned selector is the Table~\ref{tab:feature-view-results} reference model; Cov.\ is non-abstaining share; Rec.\ and Acc.\ (all) use random fallback on abstentions.}
\label{tab:agent-baseline}
\scriptsize
\renewcommand{\arraystretch}{1.04}
\setlength{\tabcolsep}{3.0pt}
\begin{tabular}{l|rrrr}
\toprule[0.8pt]
\textbf{Method} & \textbf{Cov.} & \textbf{Rec.} & \textbf{Acc.\ (all)} & \textbf{Acc.\ (called)} \\
\midrule[0.75pt]
\multicolumn{5}{l}{\textbf{Arm: \verus{}} ($n=485$)} \\
\midrule[0.45pt]
Learned selector & 1.000 & 0.414 & \textbf{0.656} & 0.656 \\
Direct agent & 0.652 & 0.542 & 0.646 & 0.725 \\
Minute estimate & 0.654 & \textbf{0.543} & 0.647 & 0.726 \\
PLE-line estimate & 0.654 & 0.541 & 0.647 & 0.726 \\
\midrule[0.75pt]
\multicolumn{5}{l}{\textbf{Arm: \coq{}} ($n=678$)} \\
\midrule[0.45pt]
Learned selector & 1.000 & 0.365 & \textbf{0.658} & 0.658 \\
Direct agent & 0.419 & \textbf{0.386} & 0.627 & 0.803 \\
Minute estimate & 0.413 & 0.384 & 0.622 & 0.796 \\
PLE-line estimate & 0.409 & 0.382 & 0.626 & 0.809 \\
\bottomrule[0.8pt]
\end{tabular}
\end{table}

Table~\ref{tab:agent-baseline} shows a sharp coverage--precision trade-off.
When \codexmodel{} commits, it selectively calls larger-gap pairs (mean \ple{} gap 7.1 vs.\ 4.5 lines on abstentions in \verus{}; 6.6 vs.\ 3.4 in \coq{}) with high precision (0.725 and 0.803).
Yet it abstains on 34.8\% of \verus{} and 58.1\% of \coq{} pairs at 21--22\,s inference per pair (6.9\,h sequentially), leaving overall accuracy below our millisecond-latency, zero-token learned selector (0.646 vs.\ 0.656 in \verus{}; 0.627 vs.\ 0.658 in \coq{}).
The two are complementary: replacing random fallback on abstentions with our learned selector raises accuracy to 0.666 in \verus{} and 0.699 (0.488 recovery) in \coq{}.

\subsection{Real-Commit Transfer}
\label{sec:real-event-validity}

To test whether controlled-event selectors transfer to real repository evolution without manual cherry-picking, we apply a deterministic pre-repair blind funnel over historical commits in \verus{}~\cite{verusRepository} (370 commits, 1,099 file pairs) and all 17 compiled CoqStoq \coq{} repositories~\cite{thompson2025rango} (including CoqEAL~\cite{rocqCommunityCoqeal}, Graph Theory~\cite{rocqCommunityGraphTheory}, and RegLang~\cite{rocqCommunityReglang}; 2,635 commits, 3,189 \texttt{.v} files).
Automated static and verifier filtering (localized proof-plus-surface edits, parent and child both verified, zero new escapes) yields 22 \verus{} and 44 \coq{} commits.
For each commit, we pair the historical parent proof (Variant~A) with a distinct verified alternative proof (Variant~B) generated blind to the child commit (22 \verus{}, 28 \coq{} distinct pairs) and repair both against the masked commit change under our 300\,s setting.

Real commits are noisier than controlled events: they mix proof-relevant and unrelated edits, omit local intent, or leave both parent proofs surviving (0-vs.-0 ties).
In total, 19 \verus{} and 27 \coq{} pairs pass verification and auditing, yielding 13 \verus{} and 7 \coq{} strict non-ties (plus 2 and 1 one-sided repair failures: 15 and 8 failure-aware comparisons).
Scored zero-shot with the frozen Table~\ref{tab:model-cost} unified primary classifier (\texttt{full\_atomic\_v2} RF clf., zero retraining), the selector chooses the lower-cost side in 16/20 strict comparisons (0.800 accuracy, 0.671 recovery; 11/13 in \verus{}, 5/7 with 1.000 AUC in \coq{}) and 18/23 failure-aware comparisons (0.783 accuracy; Table~\ref{tab:real-event-validity}), confirming zero-shot transfer to real commits.

\begin{table}[t]
\centering
\caption{Zero-shot real-commit transfer (automated blind funnel, Table~\ref{tab:model-cost} RF clf.). Funnel: verified commits $\to$ audited pairs $\to$ strict non-ties; FA includes one-sided failures.}
\label{tab:real-event-validity}
\scriptsize
\renewcommand{\arraystretch}{1.04}
\setlength{\tabcolsep}{2.4pt}
\begin{tabular*}{\columnwidth}{@{\extracolsep{\fill}}l|rrrr@{}}
\toprule[0.8pt]
\textbf{Arm (blind funnel)} & \textbf{Strict} & \textbf{Acc.\ / AUC} & \textbf{Rec.} & \textbf{FA (Acc.)} \\
\midrule[0.45pt]
\verus{} (22$\to$19$\to$13) & 11/13 & 0.846 / 0.727 & 0.626 & 13/15 (0.867) \\
\coq{} (44$\to$27$\to$7) & 5/7 & 0.714 / 1.000 & 0.860 & 5/8 (0.625) \\
\midrule[0.45pt]
\textbf{Combined} & \textbf{16/20} & \textbf{0.800} / -- & \textbf{0.671} & \textbf{18/23 (0.783)} \\
\bottomrule[0.8pt]
\end{tabular*}
\end{table}

\subsection{Repair-Agent Sensitivity}
\label{sec:repair-agent-sensitivity}

To test sensitivity to the main repair setting, we rerun repair only using both a different harness/vendor (\agycli{} v1.5.30 + \geminimodel{}) and a newer model (\codexcli{} v0.174.0 + \solmodel{}, both high effort) on a deterministic 150-pair/arm primary subset.
Audited pairs (non-tied): 146 (125) \verus{} and 150 (119) \coq{} for \agycli{}; 149 (124) \verus{} and 149 (119) \coq{} for \codexcli{}.

\begin{figure}[t]
\centering
\includegraphics[width=1.0\columnwidth]{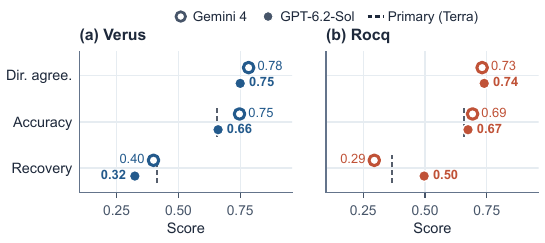}
\caption{Repair-agent sensitivity (150 pairs/arm): non-tied \ple{} direction agreement and 10-repeat held-out selector accuracy/recovery under \agycli{} (\geminimodel{}) and \codexcli{} (\solmodel{}); dashed ticks mark primary (\codexmodel{}) reference levels.}
\label{fig:repair-agent-sensitivity}
\end{figure}

The lower-cost signal persists across both alternate agents (Figure~\ref{fig:repair-agent-sensitivity}): non-tied labels agree with the main setting in 73.1--78.4\% of rows, while the stored task-held-out selector retains 0.660--0.747 accuracy and 0.295--0.496 regret recovery.

%% file: sections/08-discussion.tex
\section{Discussion} \label{sec:discussion}

\subsection{Maintainability Is Conditional}

Verifier acceptance is a property of the current artifact.
Maintainability is different: it is a relation between an accepted proof, a future change and a repair setting. This is why a static proof style cannot define maintainability on its own.
The same assertion can be useless clutter for one change and the exact bridge needed for another; the same automation can hide brittle dependencies or shield the proof from irrelevant local edits.
\tool{} makes this conditional property observable by fixing the task, event, verifier, and repair setting while changing only the accepted proof, allowing repair costs to be compared without differences in task or event difficulty.

\subsection{Repair-Cost Signals Differ by Ecosystem}

The two ecosystems differ in how much repair-cost information is exposed by proof size, layout, and solver-facing structure.

In \coq{}, the compact size and layout view gives the highest AUC (0.722) and regret recovery (0.365) among the learned feature views (Table~\ref{tab:feature-view-results}), yet learned selection still significantly outperforms pure lexical-length Greedy on \ple{} cost (10.40 versus 10.68, $p<0.001$; Table~\ref{tab:selection-uncertainty}). Combining proof lines, density, comments, and unique tokens captures tactic-script layout more reliably than raw token count alone.

In \verus{}, learned classifiers attain the lowest selected cost across all three endpoints (Table~\ref{tab:model-cost}), and adding event-family interactions to all proof and linkage features gives the highest regret recovery (0.466; Table~\ref{tab:feature-view-results}). While Greedy nearly matches learned models on \ple{} lines (11.48 vs.\ 11.46), it degrades token usage (109.98K vs.\ 106.13K for Random) and repair time (32.0\,s vs.\ 31.6\,s): sparser proofs omitting intermediate assertions or reveals can force longer SMT search, showing why size must be paired with solver-facing structure and event context.

The proof--event linkage features sharpen this distinction. In \coq{}, textual matches between the change and the proof form the weakest view (AUC 0.484), while in \verus{} they carry substantial predictive information on their own (AUC 0.622, recovery 0.363; Table~\ref{tab:feature-view-results}). This contrast suggests that maintenance-oriented guidance should consider both proof structure and its relation to the anticipated change. Proof size provides a useful starting point; the additional facts and dependencies worth making explicit depend on the proof ecosystem and the anticipated change.

\subsection{Limits of Lightweight Prediction}

These features are cheap and structural, but their predictive performance varies across event families. The event-stratified results make the difference concrete: contract evolution is the most predictable \coq{} family (AUC 0.767) but the hardest in \verus{} (AUC 0.579; Figure~\ref{fig:prediction-diagnostics}c), whereas representation refactoring and execution-behavior evolution reach 0.720 and 0.718 in \verus{}.

A refactoring or contract change can shift the repair burden from local proof steps to semantic relationships between lemmas that lightweight text features may not capture. This suggests exploring richer features---dependency graphs, proof states, and solver queries---for changes that restructure the artifact.

In Bertrand's \texttt{power\_div\_inv} (\coq{}), refactoring wraps \texttt{power\_div p q} inside a record \texttt{power\_div\_result} via \texttt{power\_div\_view}. A shorter proof (16 lines) applies \texttt{Nat.le\_antisymm} directly to the top-level equality; once the goal becomes a record equality, both branches must be rewritten (17 \ple{} lines). A 17-line variant splits via \texttt{Nat.lt\_trichotomy} upfront to isolate hypothesis \texttt{Heq}, so only the single branch closing \texttt{Heq} changes to unfold \texttt{power\_div\_view} (2 \ple{} lines).

\subsection{Implications for Proof-Agent Design}
These findings inform proof-agent design by connecting generation decisions to the subsequent maintenance burden of accepted proofs. Repair observations identify facts and relationships that need to be added or reorganized when the artifact changes, suggesting what generation guidance could address for anticipated changes.
The engineering target is therefore event-relevant explicitness:
intermediate facts, witnesses, and representation links
that are visible, local, and reusable when the artifact evolves.

These results do not establish that adding assertions or making proofs longer causes lower repair cost. Generation guidance should target facts relevant to the anticipated change; its benefit should be tested on newly generated proof pairs under the same evolution and repair settings.

Prior work illustrates how proof-engineering knowledge can inform agent design: AutoVerus provides agents with guidance on invariants and intermediate assertions~\cite{yang2025autoverus}, while Jain et al. derive recommendations for proof-agent planning and decomposition from observed expert strategies~\cite{jain2025whatsproof}. $P^3$ jointly plans implementations and proof scaffolds to reduce construction-time repair overhead~\cite{li2026p3}; our findings suggest evaluating such planning decisions by the subsequent maintenance cost as well. Maintenance-oriented guidance could likewise be incorporated into generation prompts or reusable instruction files (agent skills).

For instance, in \texttt{CommitMask::set}, extensional set equality and reusable map lemmas survive refactoring \texttt{view} to flat indices unchanged, whereas coupling to internal \texttt{(word, bit)} witnesses incurs a 20-line rewrite.
\tool{} can evaluate such guidance by measuring the repair costs of the
resulting accepted proofs under the same changes and repair settings.

%% file: sections/10-related-work.tex
\section{Related Work} \label{sec:related}

\noindent \textbf{Software maintainability and empirical design.}
Software-engineering research has long connected maintainability with analyzability, modifiability, complexity, coupling, change-proneness, and maintenance effort~\cite{iso25010,mccabe1976complexity,oman1992metrics,coleman1994metrics,chowdhury2022codemetrics}.
Classic software-evolution work emphasizes that long-lived systems must continually change~\cite{lehman1980programs}, and technical-debt research gives this observation an economic interpretation by linking design decisions to future adaptation cost~\cite{brown2010technicaldebt,maccormack2016technicaldebt}.
Modern code review is also part of this maintenance process: reviews support maintainability, knowledge transfer, and repository integration, not only defect detection~\cite{bacchelli2013codereview,sadowski2018codereview}.
\tool{} brings this outcome-oriented view to proof artifacts: rather than treating proof length or style as maintainability by definition, it evaluates accepted proofs by the future verifier-passing repair cost they leave behind.
Our evaluation is informed by empirical software-engineering work on experimental design, model validation, and randomized-algorithm assessment~\cite{kitchenham2002guidelines,tantithamthavorn2017validation,arcuri2011statistical}.

\smallskip
\noindent \textbf{Proof engineering, repair and diagnosability.}
Large verified systems expose proof maintenance as a central engineering problem~\cite{ringer2019qed,staples2014productivity}.
Prior work studies proof repair after changes~\cite{ringer2018adapting,ringer2021proof}, repair datasets~\cite{reichel2023prism}, proof-development analysis~\cite{ringer2020replica}, and regression proof checking~\cite{palmskog2018picoq}.
Viola et al. extend proof repair to quotient-type equivalences using Rocq's setoid machinery~\cite{viola2025quotient}.
CAPRI combines Isabelle proof checking with an independent edit-contract checker, distinguishing verifier acceptance from compliance with the permitted repair scope~\cite{woodcock2026capri}.
Recent studies of expert proof writing in F* and \verus{} further show that proof construction is a structured engineering process rather than a final verifier event~\cite{jain2025whatsproof}.
Quarry makes decomposition an explicit automation decision by ranking Rocq proof decompositions by estimated hammer solvability~\cite{zhang2026planning}.
Work on SMT instability, proof debugging, tactic automation, identifier-aware proof synthesis and proof deautomation further shows that proof behavior depends on context, automation choices and the visibility of intermediate structure~\cite{zhou2023mariposa,zhou2024shake,zhou2025cazamariposas,cho2024proofplumber,czajka2018hammer,sanchezstern2023passport,shi2025deautomation}.
These lines of research motivate examining automation use, referenced definitions and lemmas, intermediate reasoning steps, and their relation to a specified change.
Our work asks a complementary, upstream question: before repair begins, can two verifier-accepted proofs of the same task be distinguished by their expected repair cost?

RefactorProof directly studies proof stability under behavior-preserving program refactorings while holding the specification and evaluated proof fixed~\cite{mandiga2026refactorproof}.
It measures unchanged-proof survival and shows that some failures admit small identifier repairs; it does not equate survival with maintenance cost.
\tool{} instead measures successful repair edits and resources under a fixed repair setting, and compares accepted proof variants for the same obligation and change.
Lean Pool provides a complementary repository-level example of AI agents maintaining and optimizing formalized mathematics~\cite{ilin2026leanpool}, rather than a controlled comparison of proof-pair repair costs.

\smallskip
\noindent \textbf{Proof assistants and LLM proof agents beyond acceptance.}
Our evaluation spans SMT-backed verified programming through \verus{}~\cite{lattuada2024verus} and tactic-script theorem proving through \coq{}~\cite{bertot2004coqart}. Related systems also use Lean~\cite{demoura2015lean} and Isabelle/HOL~\cite{nipkow2002isabelle}.
Cross-language evaluation also requires comparable specifications: AlgoVeri aligns functional contracts across Dafny, Verus and Lean~\cite{zhao2026algoveri}.
Recent LLM and learning-based systems improve proof synthesis or repair for \verus{}, \coq{}, Lean, and related environments~\cite{yang2025autoverus,chen2025safe,aggarwal2024alphaverus,thompson2025rango,yang2023leandojo,song2024leancopilot,sanchezstern2020proverbot,blaauwbroek2020tactician,first2020tactok,first2023baldur,lu2024proofautomation,chakraborty2024neural,zhong2025repository}.
For systems verification, He \emph{et al.} combine LLM-guided proof-state search with symbolic tools in Isabelle~\cite{he2026neurosymbolic}.

Diva uses model diversity to generate verifier-accepted proofs for more tasks~\cite{first2022diva}.
Goedel-Code-Prover instead organizes Lean code verification through hierarchical decomposition, with a decomposition score guiding training and inference-time ranking~\cite{li2026goedel}.
Both address finding accepted proofs. Post-generation work also begins to optimize proof quality beyond acceptance; for example, ProofOptimizer simplifies accepted Lean proofs using verifier feedback~\cite{gu2025proofoptimizer}.
Proof-Refactor extracts and verifies helper declarations to turn generated Lean proofs into more modular artifacts, evaluating the results with refactoring rubrics rather than future repair cost~\cite{fu2026proofrefactor}.
\tool{} targets a different post-acceptance question: not whether a proof can be found or simplified today, but how much future repair burden an accepted proof leaves under a controlled evolution and repair setting.

Evaluation settings further distinguish construction from maintenance. Rango evaluates theorem proving on repository-derived CoqStoq tasks~\cite{thompson2025rango}, while Vero evaluates verified code generation on new specifications drawn from eBPF, LLVM, and seL4~\cite{sun2027vero}.
Repair datasets such as PRISM instead capture changes to existing proofs~\cite{reichel2023prism}.
\tool{} adds a controlled comparison of accepted proof variants for the same obligation and change, measuring successful repair edits and resources under a fixed repair setting.

%% file: sections/11-conclusion.tex
\section{Limitations and Conclusion} \label{sec:conclusion}

We introduced \tool{}, a controlled proof-evolution framework for measuring the repair burden of accepted proofs. Across \verus{} and \coq{}, accepted proofs incur different repair costs under shared changes, and pre-repair information helps select the lower-cost variant on unseen theorem tasks across both artifact and operational cost measures. Useful feature views differ by ecosystem: combining proof structure, size, and event linkage in \verus{} versus compact proof size and layout in \coq{}. These findings support maintenance-oriented generation guidance, corpus curation, and repair-aware training, whose effects can be evaluated through subsequent verified repair cost.

Three limitations qualify these findings.

First, generated evolution events cannot cover every way verified repositories change, so \tool{} treats them as controlled probes of common proof-maintenance situations rather than a full model of repository evolution.
We mitigate this threat through variant-blind generation, four balanced event families, verifier-passing reference solutions, and a transfer check on real repository commits, leaving broader \emph{repository-scale evolution} as future work.

Second, repair cost is measured under an agentic repair setting, not as an \emph{agent-independent property} of a proof; changing the agent, model, prompt, budget, verifier timeout, or patch rule can alter absolute costs.
The paired design controls this variation by fixing the task, evolution event, verifier, and repair setting across both variants.
The repair-agent sensitivity analysis further suggests that the main directional signal is not merely an artifact of one repair agent. These checks retain the original candidate proofs; generalization to other proof generators and human-written proofs remains to be studied.
Likewise, \maincost{} is an auditable artifact-level measure of proof-local patch size, not a direct measure of human review time or cognitive effort.

Third, our prediction results are event-conditioned: the selector observes the accepted proofs and public event context before repair rather than ranking proofs universally without knowing the change.
Our features are intentionally lightweight structural features rather than full proof states, dependency graphs, SMT queries, or tactic traces.
Strict paired comparisons also exclude dual-failure and tied cases, keeping labels clean and auditable while leaving \emph{richer semantic features and failure-aware objectives} for future work.

%% file: sections/13-data-availability.tex
\section{Data Availability}
All artifacts of our work are available at \artifactlink.

%% file: sections/12-supplement.tex
\lstset{basicstyle=\ttfamily\fontsize{8.3}{9.15}\selectfont}
\begingroup
\newcommand{\suppentry}[2]{\hyperref[#1]{\textbf{\ref*{#1}}\quad #2} & \pageref{#1}\\}
\newcommand{\promptentry}[2]{\quad\quad\hyperref[#1]{#2} & \pageref{#1}\\}
\ifcompactrepairprompt
\else
  \newcommand{\repairentries}{\promptentry{supp:vrepair}{Verus repair prompt}%
    \promptentry{supp:workspace}{Verus workspace instructions and Rocq repair prompt}}
\fi
\begin{center}
\small\renewcommand{\arraystretch}{1.08}
\begin{tabular*}{\linewidth}{@{\extracolsep{\fill}}lr@{}}
\toprule
\textbf{Supplementary material} & \textbf{Page}\\
\midrule
\suppentry{supp:sampling}{Candidate sampling and event coverage}
\suppentry{supp:prompts}{Stage-specific prompt templates}
\promptentry{supp:generation}{Candidate generation in Verus and Rocq}
\promptentry{supp:events}{Event generation in Verus and Rocq}
\promptentry{supp:vcontract}{Verus event artifact contract}
\promptentry{supp:rcontract}{Rocq event artifact contract}
\repairentries
\suppentry{supp:results}{Uncertainty for main selection results}
\suppentry{supp:diagnostics}{Measure-sensitivity diagnostics}
\suppentry{supp:leakage}{Leakage controls}
\bottomrule
\end{tabular*}
\end{center}
\medskip

\section{Candidate Sampling and Event Coverage}\label{supp:sampling}
\subsection{Candidate generation}
For each task, candidate proofs are generated in separate runs using the
same generation template within each ecosystem. We do not explicitly set or vary the model temperature across candidate-generation runs. Each run uses an independent
workspace and preserves the original theorem statement or program specification
and executable behavior. We retain candidates that pass the
verifier without proof-bypassing constructs.

\subsection{Event validation and coverage}
Events cover the four categories defined in the main paper symmetrically across both ecosystems. Each complete task carries four balanced evolution events (one per category), produced without access to the compared proof variants. We exclude changes confined to proof editing and require a verifier-accepted reference solution for the changed task.
Repair runs receive the public change but not the
reference solution, and must implement the change while preserving
specifications and behavior outside it.

Each task contributes one distinct proof pair evaluated across its four balanced events; retaining strict non-tie comparisons where both sides pass verification and consistency auditing yields 485 \verus{} comparisons (207 tasks, 9 projects) and 678 \coq{} comparisons (234 tasks, 17 projects).
Table~\ref{tab:retained-event-counts} reports the distribution of proof-pair/event
comparisons in the primary analysis sets.
\begin{center}
\begin{minipage}{\linewidth}
\centering
\captionof{table}{Proof-pair/event comparisons by event category in the primary analysis sets.}
\label{tab:retained-event-counts}
\small
\renewcommand{\arraystretch}{1.08}
\begin{tabular*}{\linewidth}{@{\extracolsep{\fill}}lrr@{}}
\toprule[0.8pt]
\textbf{Event category} & \textbf{\verus{}} & \textbf{\coq{}} \\
\midrule[0.45pt]
Contract evolution & 114 & 178 \\
Execution-behavior evolution & 113 & 176 \\
Boundary-case support & 125 & 173 \\
Representation refactoring & 133 & 151 \\
\midrule[0.45pt]
\textbf{Total} & \textbf{485} & \textbf{678} \\
\bottomrule[0.8pt]
\end{tabular*}
\end{minipage}
\end{center}

\clearpage
\section{Stage-Specific Prompt Templates}\label{supp:prompts}
\tool{} uses separate prompts for candidate-proof generation, evolution-event generation, and proof repair. All three stages use Codex CLI version 0.174.0 with \codexmodel{} and high reasoning effort under a unified 300-second per-attempt repair budget.
Generation prompts ask the agent to complete the original task without changing
its statement or specification. Event prompts request a modified task and a
verifier-checked reference solution. Repair prompts ask the agent to adapt an
accepted proof to the public change, without access to that reference solution.
The templates below are grouped by stage and proof ecosystem.

\subsection{Verus candidate generation}\label{supp:generation}
\begin{lstlisting}
You have a Verus source file at ./task.rs that needs formal verification.
Your goal is to fill in the proof body so that Verus verifies successfully.

This is the Baseline-Prove condition for the maintainability RQ1/RQ2 pipeline.
Use only the generic CLI tools available in this workspace; do not assume that
specialized .agents skills or helper scripts exist.

RULES:
- Do NOT modify requires, ensures, public function signatures, or executable
  behavior.
- Do NOT use assume() or admit().
- Only modify proof/ghost code such as assertions, loop invariants, proof
  blocks, and proof helper bodies.
- Run Verus after each meaningful edit and use the verifier errors to guide the
  next change.
- If the proof still fails after several distinct approaches, stop and leave the
  best attempt in task.rs.

The Verus binary is at: {verus_path}

Suggested workflow:
1. Read task.rs and identify the failing proof obligations.
2. Run:
   {verus_path} --output-json --error-format=json --time task.rs
3. Edit only the proof/ghost code.
4. Re-run the Verus command and iterate until all functions verify.

Useful reminders:
- by(nonlinear_arith) and by(bit_vector) blocks do not automatically see all
  surrounding facts; pass needed facts through local assertions or requires.
- Loops do not inherit surrounding proof context; facts needed inside a loop
  generally need to appear in loop invariants.
- For extensional equality over Seq, Set, or Map, prove domain/length facts and
  then prove pointwise equality.
\end{lstlisting}

\subsection{Rocq candidate generation}
\begin{lstlisting}
You are completing a Coq proof task.

Edit only `task.v`.
Use only files in the current workspace. Do not inspect parent directories,
source datasets, hidden oracle folders, or any reference solution.

Goal:
- Replace the admitted proof of `<THEOREM>` with a real Coq proof.
- Preserve the theorem statement exactly.
- Prefer editing only the proof block for `<THEOREM>`.
- Do not use `Admitted`, `admit`, `Axiom`, `Parameter`, `Abort`, or unsound shortcuts.
- Preserve imports, definitions, and all unrelated theorem statements.
- Verify with:
  opam exec --switch=coq-8.18 -- coqc <COQC_ARGS> task.v

Stop after `task.v` verifies.
\end{lstlisting}

\clearpage
\subsection{Verus event generation}\label{supp:events}
Both ecosystems use the four event categories defined in the main paper: contract evolution,
execution-behavior evolution, boundary-case support, and representation refactoring.

\begin{lstlisting}
You are building realistic Verus proof-maintenance benchmark events.

Use only files in the current workspace. Do not inspect parent directories,
source datasets, or hidden folders.

Files in this workspace:
- task.rs and base_task.rs: the original Verus task.
- No oracle solution is provided for repair agents; the oracle you create is
  only for offline event validation.
- EVENT_INSTRUCTIONS.md: exact artifact contract.

Create exactly 4 event directories under ./events for task <TASK>.
Each event must be a realistic verified-program evolution change, not a proof
style cleanup. Use the four paper categories: contract-evolution,
exec-behavior-evolution, boundary-case-support, or representation-refactoring.

Assigned category quota (follow strictly):
  - event_01: change_type MUST be `contract-evolution`
  - event_02: change_type MUST be `exec-behavior-evolution`
  - event_03: change_type MUST be `boundary-case-support`
  - event_04: change_type MUST be `representation-refactoring`

For each event, produce event.json, changed_task.rs, oracle_verified.rs, and patch.diff.

This is a variant-blind paper-quality generation run: no RQ1 proof variant is
available. Design events only from the original task's intended behavior and
realistic program evolution.

Run `<VERUS> --output-json --error-format=json --time oracle_verified.rs`
for each oracle and fix it until it verifies. Do not introduce any NEW
`assume()`, `admit()`, `todo!()`, `unimplemented!()`, `assert(false)`, or
`#[verifier::external_body]` (preserve any pre-existing trusted stubs or
unimplemented helper declarations already present in `base_task.rs`).

Each event must genuinely alter or strengthen the verification obligation of the
target function(s) (not a trivially equivalent edit or an unrelated helper that
leaves existing proofs unaffected), while remaining small to medium so a future
agent can repair an existing proof variant within 300s.
\end{lstlisting}

\subsection{Rocq event generation}
\begin{lstlisting}
You are building realistic Coq proof-maintenance benchmark events.

Files in this workspace:
- task.v and base_task.v: the original Coq theorem-level task.
- EVENT_INSTRUCTIONS.md: exact artifact contract.
- No RQ1 proof variant is available. This is a variant-blind paper-quality run.

Create exactly 4 event directories under ./events for task <TASK>.
The target theorem is `<THEOREM>`.

This run uses a balanced paper quota. Generate exactly one event for each
assigned category below. Use the listed directory names exactly, and set each
event.json `change_type` exactly to that category:
- event_01: contract-evolution
- event_02: exec-behavior-evolution
- event_03: boundary-case-support
- event_04: representation-refactoring

Each event must represent realistic Coq/program evolution, not a proof-style
cleanup.

For each event, produce event.json, changed_task.v, oracle_verified.v, and
patch.diff. changed_task.v should express the public post-event target shape;
use `Proof. Admitted.` only as a placeholder for the target theorem if needed.
oracle_verified.v must be a complete verified solution for the same event.

Run and fix each oracle until this command succeeds:
  opam exec --switch=coq-8.18 -- coqc <COQC_ARGS> oracle_verified.v

Do not use Admitted/admit/Axiom/Parameter/Hypothesis/Variable/Abort in
oracle_verified.v. Keep events small to medium and semantically meaningful.
\end{lstlisting}

\clearpage
\subsection{Verus event artifact contract}\label{supp:vcontract}
\begin{lstlisting}
# Maintenance Event Generation Contract

Generate exactly 4 maintenance events for `<TASK>`.

Assigned category slots:

- `events/<TASK>__event_01/`: `change_type` = `"contract-evolution"`
- `events/<TASK>__event_02/`: `change_type` = `"exec-behavior-evolution"`
- `events/<TASK>__event_03/`: `change_type` = `"boundary-case-support"`
- `events/<TASK>__event_04/`: `change_type` = `"representation-refactoring"`

Directory format:

```text
events/<event_id>/
  event.json
  changed_task.rs
  oracle_verified.rs
  patch.diff
```

`event.json` must contain:

```json
{
  "event_id": "<TASK>__event_01",
  "task": "<TASK>",
  "task_file": "<TASK>.rs",
  "title": "short human-readable title",
  "intent": "user-facing maintenance request in one or two sentences",
  "change_type": "contract-evolution",
  "expected_behavior": "what should be true after the event",
  "affected_items": ["function or spec names"],
  "difficulty": "small | medium",
  "why_realistic": "why a user would plausibly request this change"
}
```

Rules:

- The event must change user-visible behavior, public specification, supported
  input domain, executable structure, or helper spec representation. Do not
  create a proof-only cleanup.
- `changed_task.rs` should express the changed task and may fail verification
  because old proofs have not been repaired.
- `oracle_verified.rs` must be a complete verified solution for the same event.
- `patch.diff` should be a unified diff from `base_task.rs` to
  `changed_task.rs`.
- The event must be independent of the particular proof in
  any RQ1 variant. Design from the task and realistic program evolution, not
  from which proof variant looks easier to break.
- This is variant-blind: no RQ1 proof variant is available during event generation.
- Do not introduce any NEW `assume()`, `admit()`, `todo!()`, `unimplemented!()`,
  `assert(false)`, or `#[verifier::external_body]` (preserve any pre-existing
  trusted stubs or helper declarations already present in `base_task.rs`).
- Make sure each event genuinely modifies or strengthens the verification
  obligation of the target function(s) so that existing proofs must engage with
  the change (avoid no-op refactors or unused helpers).
- Verify each oracle with:
  `<VERUS> --output-json --error-format=json --time oracle_verified.rs`
\end{lstlisting}

\clearpage
\subsection{Rocq event artifact contract}\label{supp:rcontract}
\begin{lstlisting}
# Coq Maintenance Event Generation Contract

Generate exactly 4 maintenance events for `<TASK>`.
The target theorem is `<THEOREM>`.

Balanced quota assignment for this task:

1. `contract-evolution`
2. `exec-behavior-evolution`
3. `boundary-case-support`
4. `representation-refactoring`

Directory format:

```text
events/<event_id>/
  event.json
  changed_task.v
  oracle_verified.v
  patch.diff
```

Use these event directories and categories exactly:

1. `contract-evolution`
2. `exec-behavior-evolution`
3. `boundary-case-support`
4. `representation-refactoring`

`event.json` must contain:

```json
{
  "event_id": "<TASK>__event_01",
  "task_id": "<TASK>",
  "title": "short human-readable title",
  "intent": "user-facing maintenance request in one or two sentences",
  "change_type": "boundary-case-support | contract-evolution | exec-behavior-evolution | representation-refactoring",
  "expected_behavior": "what should be true after the event",
  "changed_symbols": ["<THEOREM>"],
  "difficulty": "small | medium",
  "why_realistic": "why a Coq developer would plausibly make this change"
}
```

Rules:

- Design from `base_task.v` and realistic Coq/program evolution, not from any
  particular proof variant.
- The event must change public specification, supported boundary cases,
  executable/spec behavior, or helper representation. Do not create proof-only
  cleanup.
- `changed_task.v` should express the public changed task and may contain
  `Proof. Admitted.` as a placeholder for the target theorem proof.
- `oracle_verified.v` must be a complete Coq file that verifies the same event.
- `patch.diff` should be a unified diff from `base_task.v` to `changed_task.v`.
- `oracle_verified.v` must not use Admitted/admit/Axiom/Parameter/Hypothesis/
  Variable/Abort or any other escape hatch.
- Verify each oracle with:
  `opam exec --switch=coq-8.18 -- coqc <COQC_ARGS> oracle_verified.v`
\end{lstlisting}

\clearpage
\ifcompactrepairprompt
\else
\subsection{Verus repair prompt}\label{supp:vrepair}
Both ecosystems use clean, symmetric repair prompts without extra tool skills, under a unified 300-second per-attempt repair budget.
The workspace instruction file summarizing the input files and verification command follows the prompt below.

\begin{lstlisting}
You are repairing a Verus proof after a public maintenance event.

Edit only `task.rs`.
Use only files in the current workspace. Do not inspect parent directories,
source datasets, hidden oracle folders, or any reference solution.

Context:
`task.rs` already has the public maintenance event surface applied to an
existing Verus proof variant, and currently fails verification. `event.json`
describes the event intent and `changed_task.rs` shows the public post-event
task shape (without an oracle proof).
No oracle solution is provided. Do not assume one exists.

Rules:
- Prefer editing only proof/ghost code in `task.rs` to repair the proof for
  the already-applied event surface.
- Preserve the public post-event specification and executable behavior of the event.
- Preserve imports, definitions, and unrelated functions/specifications.
- Prefer a local proof repair over an unrelated rewrite when possible.
- Do not weaken any `requires`/`ensures` specification or bypass the event.
- Do not introduce any NEW `assume()`, `admit()`, `todo!()`, `unimplemented!()`,
  `assert(false)`, or `#[verifier::external_body]` (preserve any pre-existing
  stubs already present in the input file).
- Verify with:
  <VERUS> --output-json --error-format=json --time task.rs

Stop after `task.rs` verifies.
\end{lstlisting}

\subsection{Verus repair workspace instructions}\label{supp:workspace}
\begin{lstlisting}
# RQ2 Maintenance-Event Repair Trial

Files:

- task.rs: proof variant to repair.
- event.json: user maintenance event.
- changed_task.rs: target changed task shape.
- oracle_verified.rs is intentionally absent in this trial.

Goal:

1. Apply the event to task.rs.
2. Repair proofs so task.rs verifies with:
   `<VERUS> --output-json --error-format=json --time task.rs`
3. Preserve behavior and specifications outside the event intent.
4. Do not weaken the event's changed specification.
5. Ensure the final `task.rs` implements the event described by `event.json`;
   a verified file that ignores the event is not a successful repair.
6. Do not use assume/admit/todo/unimplemented/assert(false).
\end{lstlisting}
\fi

\subsection{Rocq repair prompt}
\begin{lstlisting}
You are repairing a Coq proof after a public maintenance event.

Edit only `task.v`.
Use only files in the current workspace. Do not inspect parent directories,
source datasets, hidden oracle folders, or any reference solution.

Event:
- id: <EVENT>
- type: <CATEGORY>
- theorem: <THEOREM>
- description: <PUBLIC_DESCRIPTION>

Required public statement:
<CHANGED_STATEMENT>

A public `changed_task.v` file is present. It shows the intended post-event task shape but does not contain an oracle proof. Use it to apply the event surface to the file you are repairing.

Rules:
- Repair the target theorem so the public statement is proved exactly as written.
- If `changed_task.v` is present, preserve its public non-proof event changes.
- Preserve imports, definitions, and unrelated theorem statements (if you need an extra standard library tactic such as `Lia`, add a separate `Require Import` line rather than modifying existing import lines).
- Prefer editing only the proof of `<THEOREM>`.
- Do not weaken the statement, add assumptions, or change unrelated definitions.
- Do not use `Admitted`, `admit`, `Axiom`, `Parameter`, `Abort`, or unsound shortcuts.
- Verify with:
  opam exec --switch=coq-8.18 -- coqc <COQC_ARGS> task.v

Stop after `task.v` verifies.
\end{lstlisting}
\par
\endgroup

\clearpage
\section{Uncertainty for Main Selection Results}\label{supp:results}

Table~\ref{tab:table2-uncertainty} reports uncertainty estimates for the
primary proof-local edit (PLE) rows in Table~\mainref{tab:model-cost}{II} of the main paper. Recovery is the fraction of random-choice regret recovered. Repeated
held-out predictions are first averaged at the row level. Confidence intervals
come from theorem-task clustered bootstrap resampling; paired \(p\)-values are
clustered sign-flip tests against the Random baseline. Fold SD reports
variation across the 50 held-out folds from \(10\times5\) repeated
task-held-out evaluation.

\begin{center}
\centering
\captionof{table}{Task-cluster uncertainty for the primary PLE selection results.}
\label{tab:table2-uncertainty}
\small
\setlength{\tabcolsep}{2pt}
\renewcommand{\arraystretch}{1.13}
\begin{tabular*}{\linewidth}{@{\extracolsep{\fill}}llrrrr@{}}
\toprule[0.8pt]
\multicolumn{6}{@{}l}{\textbf{A. Estimates and 95\% confidence intervals}} \\
\midrule[0.45pt]
\textbf{Arm} & \textbf{Method} & \textbf{Rows} & \textbf{Cost} & \textbf{Recovery} & \textbf{AUC} \\
\midrule[0.45pt]
\verus{} & Random & 485 & 12.74 [9.48,18.54] & 0.00 [0.00,0.00] & 0.50 [0.50,0.50] \\
\verus{} & Greedy & 485 & 11.48 [8.89,15.97] & 0.41 [0.14,0.57] & 0.68 [0.63,0.74] \\
\verus{} & ExtraTrees clf. & 485 & 11.57 [9.00,15.97] & 0.38 [0.11,0.54] & 0.65 [0.59,0.71] \\
\verus{} & RF clf. & 485 & 11.46 [8.90,15.82] & 0.41 [0.16,0.56] & 0.68 [0.63,0.74] \\
\midrule[0.45pt]
\coq{} & Random & 678 & 11.07 [10.08,12.20] & 0.00 [0.00,0.00] & 0.50 [0.50,0.50] \\
\coq{} & Greedy & 678 & 10.68 [9.67,11.72] & 0.17 [-0.07,0.39] & 0.60 [0.55,0.66] \\
\coq{} & ExtraTrees clf. & 678 & 10.48 [9.51,11.53] & 0.25 [0.03,0.45] & 0.68 [0.63,0.73] \\
\coq{} & RF clf. & 678 & 10.40 [9.47,11.41] & 0.28 [0.06,0.48] & 0.71 [0.66,0.76] \\
\bottomrule[0.8pt]
\end{tabular*}
\par\medskip
\begin{tabular*}{\linewidth}{@{\extracolsep{\fill}}llrrrr@{}}
\toprule[0.8pt]
\multicolumn{6}{@{}l}{\textbf{B. Fold standard deviations and paired tests against Random}} \\
\midrule[0.45pt]
\textbf{Arm} & \textbf{Method} & \textbf{Cost SD} & \textbf{AUC SD} & \textbf{\(p_{\mathrm{cost}}\)} & \textbf{\(p_{\mathrm{acc}}\)} \\
\midrule[0.45pt]
\verus{} & Random & 5.19 & 0.00 & -- & -- \\
\verus{} & Greedy & 3.92 & 0.05 & $<$0.001 & $<$0.001 \\
\verus{} & ExtraTrees clf. & 3.92 & 0.05 & 0.003 & $<$0.001 \\
\verus{} & RF clf. & 3.88 & 0.05 & $<$0.001 & $<$0.001 \\
\midrule[0.45pt]
\coq{} & Random & 1.15 & 0.00 & -- & -- \\
\coq{} & Greedy & 1.09 & 0.05 & 0.298 & 0.004 \\
\coq{} & ExtraTrees clf. & 1.06 & 0.05 & 0.024 & $<$0.001 \\
\coq{} & RF clf. & 1.10 & 0.04 & 0.007 & $<$0.001 \\
\bottomrule[0.8pt]
\end{tabular*}
\end{center}

\medskip\noindent\textit{Direct comparison with Greedy.}
The theorem-clustered paired tests give a mean PLE difference
(RF clf.\ minus Greedy) of $-0.0237$ in \verus{} ($p=0.8021$) and $-0.2740$
in \coq{} ($p=0.0005$; ExtraTrees clf.\ minus Greedy is $-0.2015$, $p=0.0173$), using 485 rows/207 tasks and 678 rows/234 tasks,
respectively. Repeated held-out costs are first averaged for each comparison.
The two-sided tests flip paired cost differences jointly within theorem-task
clusters. They use the stored held-out predictions; no additional
repair runs are involved.

\clearpage
\section{Measure-Sensitivity Diagnostics}\label{supp:diagnostics}

Table~\ref{tab:label-sensitivity} reports the cost-sensitivity diagnostics
referenced by the main paper, evaluated via $5\times5$ task-grouped random forest strictly on pre-repair structural features (zero verifier-runtime or solver-resource inputs). These checks test whether the lower-cost result remains visible under
broader survival- and artifact-aware cost definitions.
The ``Artifact costs'' and ``Artifact costs + time/tokens'' rows follow the comparison rules of the main repair-cost sensitivity analysis. The latter retains an artifact-cost preference only when elapsed repair time is also no worse.

\begin{center}
\centering
\captionof{table}{Cost-sensitivity analyses under alternative lower-cost definitions (clean structural features, zero verifier-cost columns).}
\label{tab:label-sensitivity}
\small
\renewcommand{\arraystretch}{1.08}
\setlength{\tabcolsep}{3.6pt}
\begin{tabular*}{\linewidth}{@{\extracolsep{\fill}}lrrrrr@{}}
\toprule[0.8pt]
\textbf{Definition} & \textbf{Rows} & \textbf{Tasks} & \textbf{Accuracy} & \textbf{AUC} & \textbf{AUC 95\% CI} \\
\midrule[0.45pt]
\multicolumn{6}{l}{\textbf{\verus{} unified}} \\
\midrule[0.45pt]
Failure-aware & 485 & 207 & 0.639 & 0.683 & [0.664,0.709] \\
Artifact costs & 551 & 217 & 0.627 & 0.668 & [0.655,0.693] \\
Artifact costs + time/tokens & 630 & 222 & 0.527 & 0.517 & [0.503,0.540] \\
\midrule[0.55pt]
\multicolumn{6}{l}{\textbf{\coq{} complete (240 tasks)}} \\
\midrule[0.45pt]
Failure-aware & 678 & 234 & 0.640 & 0.709 & [0.696,0.729] \\
Artifact costs & 686 & 234 & 0.638 & 0.701 & [0.686,0.722] \\
Artifact costs + time/tokens & 672 & 238 & 0.596 & 0.657 & [0.635,0.684] \\
\bottomrule[0.8pt]
\end{tabular*}
\end{center}

\section{Leakage Controls}\label{supp:leakage}

Table~\ref{tab:negative-controls} reports negative controls under task-held-out
random forest diagnostics. The metadata-stripped check removes event-metadata and theorem-name features, together with \coq{} module, section, and import counts; the event-descriptor check shuffles event-related feature blocks across comparison rows while keeping other features and labels unchanged. The outcome-shuffle check randomly permutes the lower-cost-side labels and refits the diagnostic model, reporting the mean over 20 permutations.

\begin{center}
\begin{minipage}{\linewidth}
\centering
\captionof{table}{Negative controls under task-held-out random forest diagnostics.}
\label{tab:negative-controls}
\small
\renewcommand{\arraystretch}{1.08}
\setlength{\tabcolsep}{2pt}
\begin{tabular*}{\linewidth}{@{\extracolsep{\fill}}llrr@{}}
\toprule[0.8pt]
\textbf{Arm} & \textbf{Check} & \textbf{Accuracy} & \textbf{AUC} \\
\midrule[0.45pt]
\verus{} & Real labels & 0.641 & 0.679 \\
\verus{} & Metadata stripped & 0.631 & 0.679 \\
\verus{} & Event-descriptor shuffle & 0.641 & 0.675 \\
\verus{} & Outcome shuffle & 0.502 & 0.493 \\
\midrule[0.55pt]
\coq{} & Real labels & 0.639 & 0.703 \\
\coq{} & Metadata stripped & 0.631 & 0.706 \\
\coq{} & Event-descriptor shuffle & 0.624 & 0.694 \\
\coq{} & Outcome shuffle & 0.501 & 0.496 \\
\bottomrule[0.8pt]
\end{tabular*}
\end{minipage}
\end{center}